\documentclass[aps,prd,reprint,twocolumn,showkeys,nofootinbib,superscriptaddress]{revtex4-2}

\usepackage{amsmath,amssymb,amsfonts}
\usepackage{graphicx}
\usepackage{epstopdf}
\usepackage{dcolumn}
\usepackage{bm}
\usepackage{hyperref}
\usepackage{color}
\usepackage{booktabs}

\hypersetup{
    colorlinks=true,
    linkcolor=blue,
    citecolor=blue,
    urlcolor=blue
}

\begin{document}

\title{Study of Fractional Holographic $f(R)$ Gravity}

\author{Chayan Ranjit}
\email{chayanranjit@gmail.com}
\affiliation{Department of Mathematics, Egra Sarada Shashi Bhusan College, Purba Medinipur, West Bengal 721429, India}

\author{Prabir Rudra}
\email{prabir.rudra@asutoshcollege.in}
\affiliation{Department of Mathematics, Asutosh College, Kolkata 700026, India}

\author{Sujata Kundu}
\email{sujatakundu10@gmail.com}
\affiliation{Department of Information and Technology, Narula Institute of Technology, Kolkata 700109, India}

\date{\today}

\begin{abstract}
We perform a cosmological reconstruction of metric $f(R)$ gravity driven by Fractional Holographic Dark Energy (FHDE) with a Hubble horizon infrared cutoff in a spatially flat Friedmann--Lema\^{i}tre--Robertson--Walker universe. By equating the geometric dark energy sector to the FHDE energy density, we obtain an exact analytical solution to the resulting inhomogeneous Euler--Cauchy differential equation. Imposing the present-day normalization of the effective gravitational coupling ensures that the model smoothly recovers General Relativity in the appropriate limit while satisfying local gravitational constraints. Formulating a closed two-dimensional autonomous dynamical system in expansion-normalized variables, we identify an unstable matter-dominated past repeller and a stable late-time de Sitter attractor, confirming a viable cosmic expansion history. We further probe the cosmic evolution using kinematic and geometric diagnostics—including the deceleration parameter, effective equation of state, the $Om$ diagnostic, and the Statefinder pair—which consistently reveal a smooth transition from deceleration to quintessence-like acceleration without phantom-divide crossing. Finally, a sub-horizon linear scalar perturbation analysis shows that the reconstructed background enhances Hubble friction at intermediate redshifts, naturally suppressing low-redshift matter clustering relative to the standard cosmological model and offering an expansion-driven resolution to the persistent cosmic clustering tension.
\end{abstract}


\maketitle

\section{Introduction}
\label{sec:intro}

The discovery of late-time cosmic acceleration from Type Ia supernovae observations~\cite{Perlmutter1999, Riess1998} remains a cornerstone of modern physical cosmology. While the standard $\Lambda\text{CDM}$ paradigm provides a remarkably economical fit to Cosmic Microwave Background (CMB) anisotropies, it is confronted by enduring theoretical challenges—most notably the cosmological constant fine-tuning and cosmic coincidence problems~\cite{Weinberg1989, Martin2012}. Concurrently, high-precision cosmological surveys have exposed persistent observational discrepancies within $\Lambda\text{CDM}$~\cite{DiValentino2021}. Prominent among these is the clustering tension, quantified by the parameter $S_8 \equiv \sigma_8 \sqrt{\Omega_{m0}/0.3}$, where early-universe CMB measurements from the \textit{Planck} satellite~\cite{Planck2020} predict a systematically higher amplitude of matter fluctuations than direct low-redshift Large-Scale Structure (LSS) probes, including weak gravitational lensing and Redshift Space Distortion (RSD) measurements from BOSS, eBOSS, DES, and DESI~\cite{Alam2021, Abbott2022, DESI2024}.

These theoretical and observational anomalies motivate dynamical dark energy models and modified theories of gravity rooted in fundamental quantum principles~\cite{Copeland2006, Nojiri2017}. A compelling candidate is Holographic Dark Energy (HDE)~\cite{Cohen1999, Li2004}, which applies the holographic principle to cosmological horizons, bounding the vacuum energy density by $\rho_{\text{HDE}} = 3c^2 M_p^2 L^{-2}$, where $L$ is an infrared (IR) length cutoff. In conventional HDE, choosing the local Hubble horizon ($L = H^{-1}$) fails to drive late-time acceleration, forcing the use of the future event horizon despite its inherent causality issues~\cite{Li2004, Saridakis2018}. Recently, non-local quantum gravitational corrections and memory effects have been incorporated into horizon thermodynamics via fractional calculus, yielding Fractional Holographic Dark Energy (FHDE)~\cite{Trivedi2024, Calcagni2012, Calcagni2017}. In this framework, the Bekenstein--Hawking area law is generalized to:
\begin{equation}
S_{\text{FH}} = C \, A^{\frac{2+\alpha}{2\alpha}}, \qquad \alpha \in (1, 2],
\label{eq:entropy}
\end{equation}
where $\alpha$ is the fractional order parameter (recovering standard entropy at $\alpha = 2$). This modification alters the holographic energy density scaling to $\rho_{\text{FHDE}} = 3c^2 M_p^2 L^{\frac{2-3\alpha}{\alpha}}$, which crucially enables viable late-time cosmic acceleration even with the causally consistent Hubble horizon cutoff $L = H^{-1}$~\cite{Trivedi2024, Mazumdar2026}.

An alternative and complementary avenue is to attribute cosmic acceleration to geometric modifications of the Einstein--Hilbert action, as in metric $f(R)$ gravity~\cite{Nojiri2006, Sotiriou2010, DeFelice2010}. A powerful bottom-up method to connect quantum-motivated dark energy with modified gravity is the cosmological reconstruction scheme~\cite{Nojiri2006, Dunsby2010, Karami2011}, wherein the effective geometric energy density of $f(R)$ gravity is mapped directly onto a target dark energy density to determine the underlying Lagrangian. While FHDE-driven reconstruction has recently been investigated within symmetric teleparallel $f(Q)$ gravity~\cite{Mazumdar2026, Saha2025}, an exact analytical reconstruction of metric $f(R)$ gravity from FHDE—paired with a rigorous global phase-space stability analysis, geometric diagnostics, and sub-horizon structure formation study—has not yet been established.

Furthermore, background reconstruction alone is insufficient to guarantee a physically viable cosmology. A consistent modified gravity model must exhibit an unstable matter-dominated past repeller to allow structure formation, evolve smoothly into a stable late-time accelerated attractor~\cite{Chen2009}, satisfy kinematic and geometric consistency tests, and reproduce the observed growth of linear matter perturbations parameterized by $f\sigma_8(z)$. In this work, we derive the exact analytical form of metric $f(R)$ gravity reconstructed from FHDE with a Hubble horizon cutoff, enforcing the present-day normalization $f_R(R_0) = 1$ to preserve standard General Relativity locally. We then formulate a closed two-dimensional autonomous dynamical system in expansion-normalized variables $(x, y) = (\sqrt{\Omega_{\text{DE}}}, R/6H^2)$ to classify the global phase-space topology and Jacobian stability, and we examine the deceleration parameter $q(z)$, effective equation of state $w_{\text{eff}}(z)$, $Om(z)$ diagnostic~\cite{Sahni2008}, and Statefinder pair $\{r, s\}$~\cite{Sahni2003}. Finally, we solve the modified sub-horizon linear perturbation equations to evaluate $f\sigma_8(z)$, demonstrating that the reconstructed background naturally suppresses low-redshift matter clustering and alleviates the cosmic $S_8/\sigma_8$ tension.

The manuscript is organized as follows: In Sec.~\ref{sec:reconstruction}, we present the metric $f(R)$ formalism and derive the exact analytical reconstruction from FHDE. In Sec.~\ref{sec:dynamics}, we construct the autonomous dynamical system and analyze the stability of its critical points. In Sec.~\ref{sec:diagnostics}, we evaluate the cosmological parameters and geometric diagnostics to benchmark the expansion history against $\Lambda\text{CDM}$. In Sec.~\ref{sec:perturbations}, we develop the sub-horizon linear scalar perturbation theory and compare the resulting $f\sigma_8(z)$ evolution against $\Lambda\text{CDM}$. Our conclusions are summarized in Sec.~\ref{sec:conclusion}.

\section{Cosmological Reconstruction of $f(R)$ Gravity from FHDE}
\label{sec:reconstruction}

We consider a spatially flat Friedmann--Lema\^{i}tre--Robertson--Walker (FLRW) universe described by the metric:
\begin{equation}
ds^2 = -dt^2 + a^2(t)\delta_{ij}dx^i dx^j,
\label{eq:metric}
\end{equation}
where $a(t)$ is the cosmological scale factor. The action for metric $f(R)$ gravity in the presence of matter fields is given by:
\begin{equation}
S = \int d^4x \sqrt{-g} \left[ \frac{1}{2\kappa^2} f(R) + \mathcal{L}_m \right],
\label{eq:action}
\end{equation}
where $\kappa^2 \equiv 8\pi G = 1$, and $f(R)$ is a general function of the Ricci scalar $R$. Writing $f(R) \equiv R + F(R)$, the modified Einstein field equations are obtained by varying the action with respect to the metric:
\begin{equation}
(1 + F_R) R_{\mu\nu} - \frac{1}{2}(R + F) g_{\mu\nu} - (\nabla_\mu \nabla_\nu - g_{\mu\nu} \Box) F_R = T_{\mu\nu}^{(m)},
\label{eq:field_eqs}
\end{equation}
where $F_R \equiv dF/dR$ and $\Box \equiv \nabla_\mu \nabla^\mu$. For the flat FLRW metric (\ref{eq:metric}), the Ricci scalar is:
\begin{equation}
R = 6(2H^2 + \dot{H}),
\label{eq:Ricci_FLRW}
\end{equation}
where $H \equiv \dot{a}/a$ is the Hubble parameter. Evaluating the $00$-component of Eq.~(\ref{eq:field_eqs}) yields the modified first Friedmann equation:
\begin{equation}
3H^2 = \rho_m + \rho_{\text{DE}}^{\text{geom}},
\label{eq:friedmann1}
\end{equation}
where the geometric dark energy density $\rho_{\text{DE}}^{\text{geom}}$ is identified as:
\begin{equation}
\rho_{\text{DE}}^{\text{geom}} = \frac{1}{2}(R F_R - F) - 3H^2 F_R - 3H\dot{F}_R.
\label{eq:rho_geom}
\end{equation}

In the Fractional Holographic Dark Energy (FHDE) framework~\cite{Trivedi2024}, the energy density with the Hubble horizon cutoff $L = H^{-1}$ takes the form:
\begin{equation}
\rho_{\text{FHDE}} = 3c^2 M_p^2 L^{\frac{2-3\alpha}{\alpha}} = 3c^2 H^{2\gamma}, \quad \gamma \equiv \frac{3\alpha - 2}{2\alpha},
\label{eq:rho_FHDE}
\end{equation}
where $c$ is a dimensionless parameter, $M_p = 1$, and $\alpha \in (1, 2]$ enforces $\gamma \in (1/2, 1]$. Along the cosmological trajectory characterized by the expansion deceleration parameter $\epsilon \equiv -\dot{H}/H^2 = 1 + q$, the Ricci scalar is related to the Hubble rate via:
\begin{equation}
R = 6(2 - \epsilon)H^2 \equiv \xi H^2 \implies H^2 = \frac{R}{\xi}, \quad \xi \equiv 6(2 - \epsilon).
\label{eq:R_H_relation}
\end{equation}
Differentiating Eq.~(\ref{eq:R_H_relation}) with respect to cosmic time gives:
\begin{equation}
\dot{R} = 2\xi H \dot{H} = -2\epsilon H (\xi H^2) = -2\epsilon H R.
\label{eq:Rdot}
\end{equation}
Using $\dot{F}_R = \dot{R} F_{RR}$, the terms in Eq.~(\ref{eq:rho_geom}) transform into:
\begin{align}
-3H^2 F_R &= -\frac{3}{\xi} R F_R = -\frac{1}{2(2 - \epsilon)} R F_R, \\
-3H\dot{F}_R &= -3H(-2\epsilon H R) F_{RR} = \frac{6\epsilon}{\xi} R^2 F_{RR} = k_0 R^2 F_{RR},
\end{align}
where $k_0 \equiv \frac{\epsilon}{2 - \epsilon}$. Equating the geometric dark energy density $\rho_{\text{DE}}^{\text{geom}}$ with the FHDE density $\rho_{\text{FHDE}} = 3c^2 \xi^{-\gamma} R^\gamma$ yields:
\begin{equation}
k_0 R^2 \frac{d^2 F}{dR^2} + \left[ \frac{1 - \epsilon}{2(2 - \epsilon)} \right] R \frac{dF}{dR} - \frac{1}{2} F = 3c^2 \xi^{-\gamma} R^\gamma.
\label{eq:euler_cauchy}
\end{equation}
Equation~(\ref{eq:euler_cauchy}) is an inhomogeneous Euler--Cauchy differential equation.

Assuming a particular power-law solution $F_p(R) = A R^\gamma$, substitution into Eq.~(\ref{eq:euler_cauchy}) gives:
\begin{equation}
A = \frac{6(2 - \epsilon)c^2 \xi^{-\gamma}}{2\epsilon\gamma^2 + (1 - 3\epsilon)\gamma + (\epsilon - 2)}.
\label{eq:A_coeff}
\end{equation}
The homogeneous equation $k_0 m(m - 1) + \frac{1-\epsilon}{2(2-\epsilon)}m - \frac{1}{2} = 0$ yields the physically viable decaying characteristic root $m_1$:
\begin{equation}
m_1 = \frac{3\epsilon - 1 - \sqrt{\epsilon^2 + 10\epsilon + 1}}{4\epsilon}.
\label{eq:m_root}
\end{equation}
To satisfy local gravity tests and preserve the Newtonian gravitational constant at the present epoch ($z = 0, R = R_0$), we impose the standard normalization condition~\cite{Mazumdar2026}:
\begin{equation}
f_R(R_0) = 1 + F_R(R_0) = 1 \implies F_R(R_0) = 0.
\label{eq:boundary_cond}
\end{equation}
This condition determines the integration constant $C_1 = -\frac{\gamma A}{m_1} R_0^{\gamma - m_1}$, producing the exact analytical reconstructed $f(R)$ function:
\begin{equation}
f(R) = R + A R^\gamma \left[ 1 - \frac{\gamma}{m_1} \left( \frac{R}{R_0} \right)^{m_1 - \gamma} \right].
\label{eq:fR_final}
\end{equation}
In the limit $c \to 0 \implies A \to 0$, Eq.~(\ref{eq:fR_final}) smoothly reduces to $f(R) = R$, strictly recovering General Relativity.

\section{Phase-Space Dynamics and Critical Point Stability}
\label{sec:dynamics}

To examine the global asymptotic behavior of the reconstructed $f(R)$ cosmology without coordinate dependence, we formulate an autonomous dynamical system. We introduce normalized dimensionless phase-space variables:
\begin{equation}
x \equiv \sqrt{\Omega_{\text{DE}}} = c H^{\gamma - 1} \in [0, 1], \qquad y \equiv \frac{R}{6H^2} = 2 + \frac{\dot{H}}{H^2}.
\label{eq:variables_xy}
\end{equation}
From the first Friedmann constraint (\ref{eq:friedmann1}), the cosmological matter density is:
\begin{equation}
\Omega_m = 1 - x^2.
\label{eq:matter_density}
\end{equation}
The deceleration parameter is given by $q = -1 - \dot{H}/H^2 = 1 - y$.

Differentiating $x$ with respect to the e-folding parameter $N \equiv \ln a$:
\begin{equation}
\frac{dx}{dN} = \frac{1}{H}\frac{dx}{dt} = (\gamma - 1) c H^{\gamma - 2} \frac{\dot{H}}{H} = (\gamma - 1) x \frac{\dot{H}}{H^2}.
\end{equation}
Since $\dot{H}/H^2 = y - 2$, the autonomous equation for $x$ is:
\begin{equation}
\frac{dx}{dN} = (\gamma - 1) x (y - 2).
\label{eq:dxdN}
\end{equation}

From the FHDE continuity equation $\dot{\rho}_{\text{DE}} + 3H(1 + w_{\text{DE}})\rho_{\text{DE}} = 0$ with $\rho_{\text{DE}} = 3c^2 H^{2\gamma}$, the dark energy equation of state parameter satisfies:
\begin{equation}
w_{\text{DE}} = -1 - \frac{2\gamma}{3}(y - 2).
\label{eq:wDE}
\end{equation}
The effective equation of state for the cosmic fluid is $w_{\text{eff}} = x^2 w_{\text{DE}}$. Using the cosmological relation $\dot{H}/H^2 = -(3/2)(1 + w_{\text{eff}})$:
\begin{equation}
y - 2 = -\frac{3}{2}\left[ 1 - x^2 - \frac{2\gamma}{3}x^2(y - 2) \right].
\end{equation}
Solving for $y$ establishes the algebraic constraint manifold $\Sigma(x, y) = 0$:
\begin{equation}
y(x) = 2 - \frac{3(1 - x^2)}{2(1 - \gamma x^2)}.
\label{eq:invariant_manifold}
\end{equation}
Substituting Eq.~(\ref{eq:invariant_manifold}) into Eq.~(\ref{eq:dxdN}) produces the closed one-dimensional flow along the physical trajectory:
\begin{equation}
\frac{dx}{dN} = -\frac{3(\gamma - 1) x (1 - x^2)}{2(1 - \gamma x^2)}.
\label{eq:flow_closed}
\end{equation}

Setting $dx/dN = 0$ yields two distinct physical critical points:
\begin{enumerate}
    \item \textbf{Matter-Dominated Past Source ($P_M$):} Defined by $x_M = 0 \implies \Omega_{\text{DE}} = 0, \Omega_m = 1$. From Eq.~(\ref{eq:invariant_manifold}), $y_M = 2 - 3/2 = 1/2$. The deceleration parameter is:
    \begin{equation}
    q_M = 1 - y_M = +\frac{1}{2},
    \end{equation}
    which precisely reproduces the dust-dominated Einstein--de Sitter expansion ($a \propto t^{2/3}$). The Jacobian eigenvalue evaluated at $P_M$ is:
    \begin{equation}
    \mu_M = \left.\frac{d}{dx}\left(\frac{dx}{dN}\right)\right|_{x=0} = -\frac{3}{2}(\gamma - 1) = \frac{3}{2}(1 - \gamma) > 0.
    \end{equation}
    Because $\gamma \in (1/2, 1)$, $\mu_M > 0$, establishing that $P_M$ is an \textbf{unstable past source (repeller)}, which ensures an adequately long matter-dominated epoch for gravitational structure formation.

    \item \textbf{Late-Time de Sitter Attractor ($P_{\text{dS}}$):} Defined by complete dark energy domination $x_{\text{dS}} = 1 \implies \Omega_{\text{DE}} = 1, \Omega_m = 0$. From Eq.~(\ref{eq:invariant_manifold}), $y_{\text{dS}} = 2$. The deceleration parameter is:
    \begin{equation}
    q_{\text{dS}} = 1 - 2 = -1, \quad w_{\text{eff}} = -1.
    \end{equation}
    The Jacobian stability eigenvalue evaluated at $P_{\text{dS}}$ is:
    \begin{equation}
    \mu_{\text{dS}} = \left.\frac{d}{dx}\left(\frac{dx}{dN}\right)\right|_{x=1} = -\frac{3(1 - \gamma)}{1 - \gamma} = -3 < 0.
    \end{equation}
    Because $\mu_{\text{dS}} = -3 < 0$, perturbations decay exponentially as $\delta\Omega_{\text{DE}} \propto e^{-3N} \propto a^{-3}$. Thus, $P_{\text{dS}}$ is a \textbf{stable late-time cosmic attractor}.
\end{enumerate}

\begin{table}[t]
\caption{\label{tab:critical_points} Critical points, phase-space coordinates, kinematic parameters, equation of state, Jacobian eigenvalues, and linear stability classifications for the reconstructed $f(R)$ FHDE dynamical system.}
\renewcommand{\arraystretch}{1.35}
\begin{ruledtabular}
\begin{tabular*}{\columnwidth}{@{\extracolsep{\fill}}lcccccc}
Point & $x_c$ & $y_c$ & $q$ & $w_{\text{eff}}$ & $\mu_1$ & Stability \\
\hline
$P_M$ & $0$ & $1/2$ & $+1/2$ & $0$ & $\dfrac{3(1-\gamma)}{2} > 0$ & Past Repeller \\
$P_{\text{dS}}$ & $1$ & $2$ & $-1$ & $-1$ & $-3$ & Stable Attractor \\
\end{tabular*}
\end{ruledtabular}
\end{table}

\begin{figure}[t]
\centering
\includegraphics[width=\columnwidth]{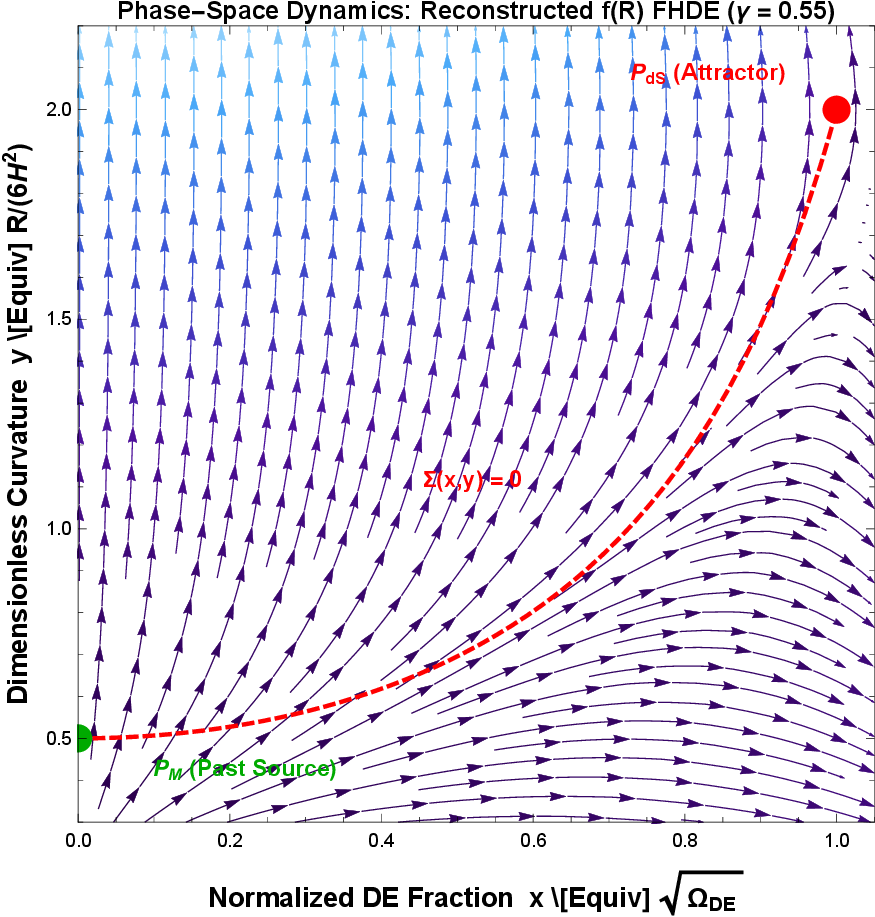}
\caption{\label{fig:phase_portrait} Phase-space trajectories of the reconstructed $f(R)$ FHDE cosmological model in the $(x, y)$ plane for $\gamma = 0.55$ ($\alpha \approx 1.05$). Directional stream arrows illustrate trajectories departing from the unstable past matter-dominated source $P_M(0, 1/2)$ and asymptotically converging onto the stable late-time de Sitter attractor $P_{\text{dS}}(1, 2)$. The red dashed curve marks the physical invariant manifold $y(x)$.}
\end{figure}

\begin{figure}[t]
\centering
\includegraphics[width=\columnwidth]{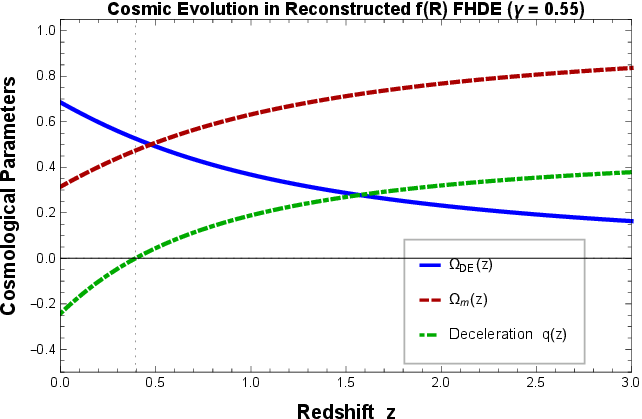}
\caption{\label{fig:cosmo_evolution} Cosmological evolution of the dark energy density $\Omega_{\text{DE}}(z)$ (blue solid line), matter density $\Omega_m(z)$ (red dashed line), and deceleration parameter $q(z)$ (green dot-dashed line) as a function of redshift $z$ for $\gamma = 0.55$ and $\Omega_{m0} = 0.315$. Cosmic deceleration ($q > 0$) transitions smoothly to acceleration ($q < 0$) at $z_{\text{tr}} \approx 0.5$ with present value $q(0) \approx -0.24$.}
\end{figure}

\section{Cosmological Parameters and Geometric Diagnostics}
\label{sec:diagnostics}

To further test the physical viability of the reconstructed $f(R)$ FHDE model against standard $\Lambda\text{CDM}$, we evaluate its kinematic and geometric diagnostics across cosmic redshift $z$. From the normalized dark energy variable $x(z) = \sqrt{\Omega_{\text{DE}}(z)} = c H^{\gamma - 1}$, the dimensionless Hubble expansion rate $E(z) \equiv H(z)/H_0$ is directly obtained via:
\begin{equation}
E(z) = \left[\frac{x(z)}{x_0}\right]^{\frac{1}{\gamma - 1}}, \qquad x_0 = \sqrt{1 - \Omega_{m0}}.
\label{eq:Ez_x}
\end{equation}

\subsection{Deceleration Parameter and Equation of State}

Using the invariant manifold relation $y(x)$ from Eq.~(\ref{eq:invariant_manifold}), the deceleration parameter $q(z) = 1 - y(x)$ takes the closed analytical form:
\begin{equation}
q(z) = -1 + \frac{3\left[1 - x^2(z)\right]}{2\left[1 - \gamma x^2(z)\right]}.
\label{eq:qz_explicit}
\end{equation}
Similarly, the total effective equation of state $w_{\text{eff}}(z) = (2q - 1)/3$ and the dark energy equation of state $w_{\text{DE}}(z) = w_{\text{eff}}/x^2$ are given by:
\begin{align}
w_{\text{eff}}(z) &= -1 + \frac{1 - x^2(z)}{1 - \gamma x^2(z)} = -\frac{(1 - \gamma)x^2(z)}{1 - \gamma x^2(z)}, \label{eq:weff_explicit} \\
w_{\text{DE}}(z) &= -\frac{1 - \gamma}{1 - \gamma x^2(z)}. \label{eq:wde_explicit}
\end{align}

\begin{figure}[t]
\centering
\includegraphics[width=\columnwidth]{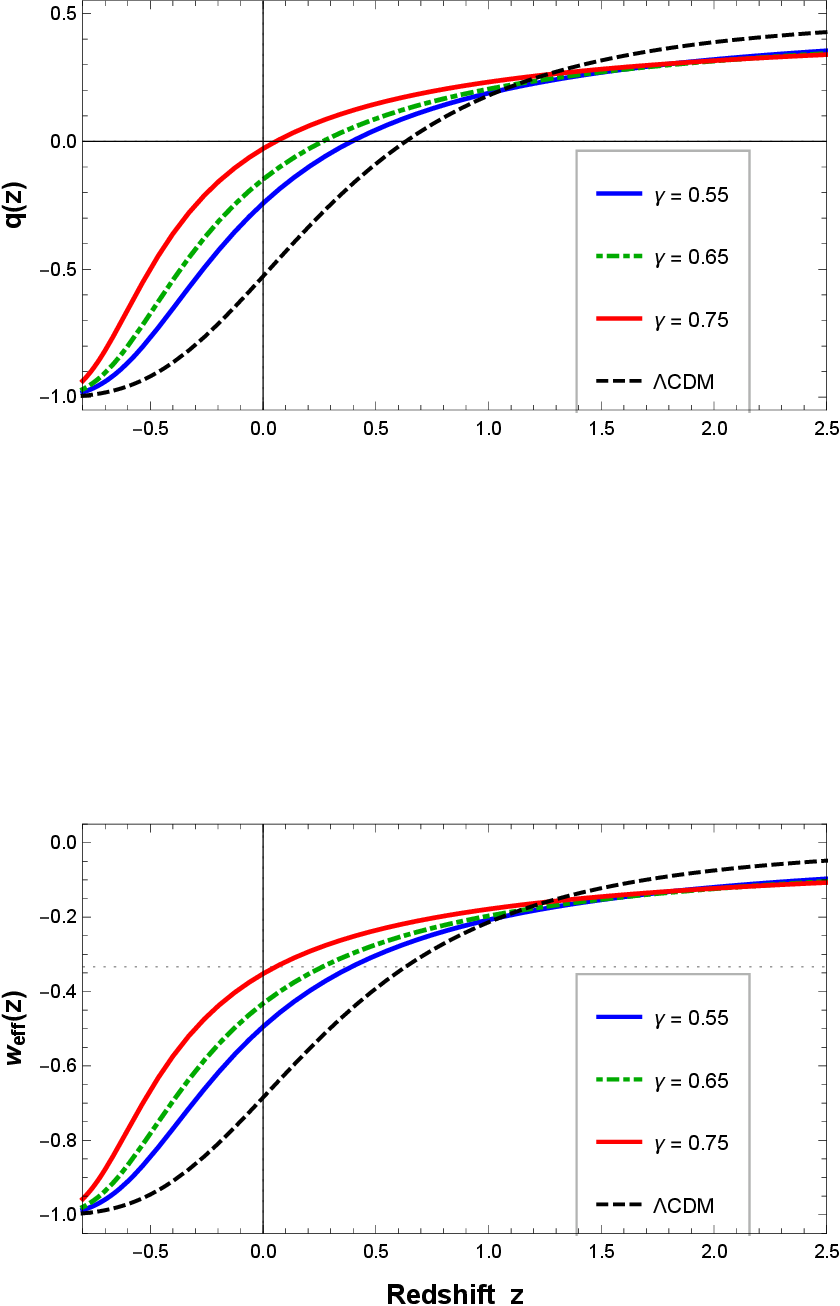}
\caption{\label{fig:eos_q_fR} Redshift evolution of (top) the deceleration parameter $q(z)$ and (bottom) the effective equation of state $w_{\text{eff}}(z)$ for the reconstructed $f(R)$ FHDE model across $\gamma = 0.55, 0.65, 0.75$ ($\Omega_{m0} = 0.315$), compared with flat $\Lambda\text{CDM}$ (black dashed line). The model smoothly transitions from matter-dominated deceleration ($q > 0, w_{\text{eff}} \to 0$) to late-time acceleration ($q < 0, w_{\text{eff}} < -1/3$) without crossing the phantom divide.}
\end{figure}

As illustrated in Fig.~\ref{fig:eos_q_fR}, $q(z)$ transitions smoothly from $q \to +1/2$ at high redshift to negative values at late times, asymptotically approaching the de Sitter limit $q \to -1$ in the far future ($z \to -1$). Simultaneously, $w_{\text{eff}}(z)$ crosses the acceleration threshold $-1/3$ at low redshift while remaining strictly above $-1$. Because $w_{\text{DE}}(z)$ stays within the quintessence regime ($-1 < w_{\text{DE}} < -1/3$ at low redshift), the model avoids phantom-divide crossing and its associated ghost instabilities.

\subsection{$Om(z)$ and Statefinder $\{r, s\}$ Diagnostics}

To distinguish our reconstructed model from $\Lambda\text{CDM}$ using purely geometric quantities~\cite{Sahni2008, Mazumdar2026}, we compute the $Om(z)$ diagnostic:
\begin{equation}
Om(z) = \frac{E^2(z) - 1}{(1 + z)^3 - 1}.
\label{eq:Om_def}
\end{equation}
For flat $\Lambda\text{CDM}$, $Om(z) = \Omega_{m0}$ remains strictly constant across all redshifts. A negative slope ($dOm/dz < 0$) signifies quintessence-like dynamics ($w_{\text{DE}} > -1$), whereas a positive slope indicates phantom behavior ($w_{\text{DE}} < -1$).

\begin{figure}[t]
\centering
\includegraphics[width=\columnwidth]{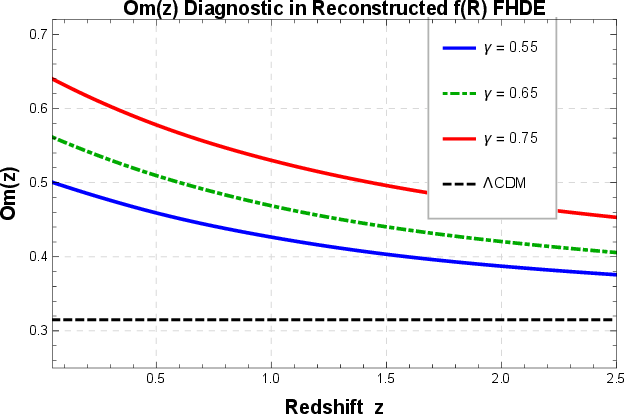}
\caption{\label{fig:om_fR} Evolution of the $Om(z)$ diagnostic as a function of redshift $z$ for $\gamma = 0.55, 0.65, 0.75$. The persistent negative slope confirms quintessence-like dark energy behavior, clearly distinguishing the reconstructed $f(R)$ FHDE model from the constant $\Lambda\text{CDM}$ benchmark ($Om(z) = 0.315$, black dashed line).}
\end{figure}

We further examine the higher-order geometric Statefinder pair $\{r, s\}$~\cite{Sahni2003}, defined in terms of $q$ and $N = \ln a$ as:
\begin{equation}
r = 2q^2 + q - \frac{dq}{dN}, \qquad s = \frac{r - 1}{3(q - 1/2)},
\label{eq:statefinder_def}
\end{equation}
where the fixed point $(r, s) = (1, 0)$ corresponds to the standard $\Lambda\text{CDM}$ model and $(r, q) = (1, -1)$ represents the de Sitter phase.

\begin{figure}[t]
\centering
\includegraphics[width=\columnwidth]{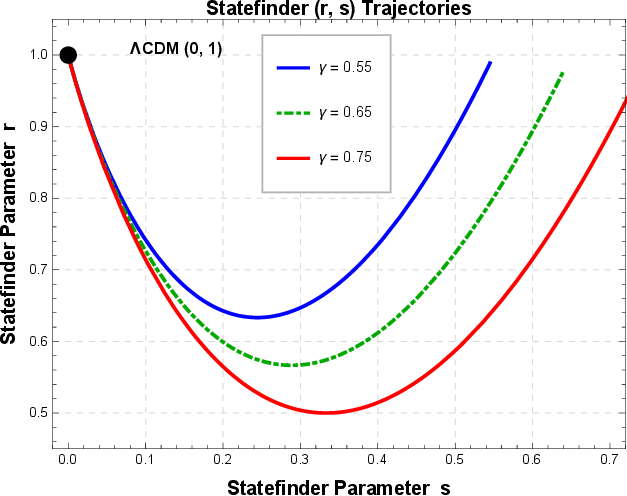}
\caption{\label{fig:statefinder_fR} Evolutionary trajectories in the $(r, s)$ Statefinder plane for $\gamma = 0.55, 0.65, 0.75$. All trajectories evolve through the quintessence region ($r < 1, s > 0$) and asymptotically converge onto the $\Lambda\text{CDM}$ fixed point $(r, s) = (1, 0)$ (black dot) at late times.}
\end{figure}

Figures~\ref{fig:om_fR} and \ref{fig:statefinder_fR} demonstrate full consistency across independent geometric probes: $Om(z)$ exhibits a monotonic negative slope for all viable values of $\gamma$, and the $(r, s)$ trajectories reside entirely within the quintessence region ($r < 1, s > 0$) before asymptotically converging onto the $\Lambda\text{CDM}$ fixed point $(1, 0)$ at late times.

\section{Linear Cosmological Perturbations and Large-Scale Structure}
\label{sec:perturbations}

To assess the observational viability of the reconstructed $f(R)$ FHDE framework against Large-Scale Structure (LSS) clustering measurements, we examine the evolution of linear scalar matter perturbations in the conformal Newtonian gauge:
\begin{equation}
ds^2 = -(1 + 2\Phi)dt^2 + a^2(t)(1 - 2\Psi)\delta_{ij}dx^i dx^j.
\label{eq:perturbed_metric}
\end{equation}
In the absence of anisotropic shear stress from cosmic matter, the spatial off-diagonal field equations enforce $\Phi = \Psi$.

On sub-horizon scales ($k \gg aH$), cold dark matter behaves as a pressureless fluid ($w_m = 0$, $c_{s,m}^2 = 0$). Taking canonical sound speeds for the holographic dark energy component ($c_{s,\text{DE}}^2 \sim 1$), acoustic pressure prevents dark energy from clustering on sub-horizon scales ($\delta_{\text{DE}} \ll \delta_m$). The continuity and Euler equations in Fourier space yield:
\begin{equation}
\ddot{\delta}_m + 2H\dot{\delta}_m + \frac{k^2}{a^2}\Phi = 0.
\label{eq:delta_second_t}
\end{equation}

In metric $f(R)$ gravity, the modified Poisson equation on sub-horizon scales takes the form:
\begin{equation}
\frac{k^2}{a^2}\Phi = -4\pi G_{\text{eff}}(a, k) \bar{\rho}_m \delta_m = -\frac{3}{2}H^2 \left( \frac{G_{\text{eff}}}{G} \right) \Omega_m(a)\delta_m,
\label{eq:poisson_mod}
\end{equation}
where the effective gravitational coupling is given by the standard scalaron relation~\cite{DeFelice2010}:
\begin{equation}
\frac{G_{\text{eff}}}{G} = \frac{1}{f_R}\left[ \frac{1 + 4\frac{k^2}{a^2}\frac{F_{RR}}{f_R}}{1 + 3\frac{k^2}{a^2}\frac{F_{RR}}{f_R}} \right].
\label{eq:Geff}
\end{equation}
Because the present-day boundary condition enforces $f_R(R_0) = 1$ and $F_{RR} \ll 1$ in the background cosmological regime, $G_{\text{eff}} \approx G$.

Transforming the time derivative to scale factor $a$ via $d/dt = aH d/da$ transforms Eq.~(\ref{eq:delta_second_t}) into:
\begin{equation}
\frac{d^2\delta_m}{da^2} + \left[ \frac{2 - q(a)}{a} \right]\frac{d\delta_m}{da} - \frac{3}{2}\frac{\Omega_m(a)}{a^2}\left( \frac{G_{\text{eff}}}{G} \right)\delta_m = 0,
\label{eq:delta_second_a}
\end{equation}
where $\Omega_m(a) = 1 - x^2(a)$ and $q(a) = -1 + \frac{3(1 - x^2)}{2(1 - \gamma x^2)}$.

\begin{figure}[t]
\centering
\includegraphics[width=\columnwidth]{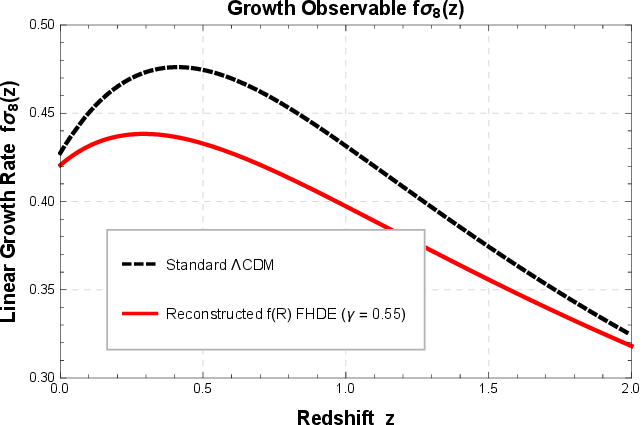}
\caption{\label{fig:growth_fR} Evolution of the linear growth rate observable $f\sigma_8(z)$ as a function of redshift $z \in [0, 2]$. The reconstructed $f(R)$ FHDE model ($\gamma = 0.55$, red solid line) is compared against the standard flat $\Lambda\text{CDM}$ benchmark ($\Omega_{m0} = 0.315$, $\sigma_8(0) = 0.811$, black dashed line). The modified expansion history enhances Hubble friction at intermediate redshifts, naturally suppressing structure growth at low redshifts and easing the cosmic $\sigma_8 / S_8$ tension.}
\end{figure}

The observable growth parameter $f\sigma_8(z)$ accessible to galaxy redshift-space distortion surveys is:
\begin{equation}
f\sigma_8(z) = f(z)\,\sigma_8(0)\frac{\delta_m(z)}{\delta_m(z=0)},
\label{eq:fsigma8_def}
\end{equation}
where $f(a) \equiv d\ln\delta_m/d\ln a$ and $\sigma_8(0)$ denotes the present root-mean-square matter density fluctuation in a sphere of radius $8\,h^{-1}\text{Mpc}$.

The numerical solution of Eq.~(\ref{eq:delta_second_a}) is shown in Fig.~\ref{fig:growth_fR}. In the deep matter era ($z \ge 2$), dark energy is diluted ($\Omega_{\text{DE}} \to 0, \Omega_m \to 1$), and the model smoothly converges to standard Einstein--de Sitter behavior ($\delta_m \propto a, f \to 1$). At intermediate and low redshifts ($z < 1.5$), the fractional curvature scaling modifies the expansion rate and enhances the Hubble drag, inducing a systematic suppression in $f\sigma_8(z)$ compared to $\Lambda\text{CDM}$. This provides an expansion-driven mechanism to alleviate the $\sigma_8 / S_8$ tension reported by RSD and cosmic shear surveys without fine-tuning.

\section{Conclusions}
\label{sec:conclusion}

In this paper, we have developed a cosmological reconstruction of metric $f(R)$ gravity from Fractional Holographic Dark Energy (FHDE) with the Hubble horizon cutoff. By mapping the geometric dark energy density of $f(R)$ gravity to the FHDE density $\rho_{\text{FHDE}} = 3c^2 H^{2\gamma}$, we derived the exact analytical form of $f(R)$ as a solution to an inhomogeneous Euler--Cauchy differential equation. Enforcing $f_R(R_0) = 1$ ensures that standard General Relativity is recovered at the current epoch and satisfies local gravitational constraints.

The reconstructed autonomous dynamical system admits an unstable matter-dominated past source $P_M(0, 1/2)$ with standard dust deceleration ($q = 1/2$), which guarantees an adequate epoch for cosmic structure formation. The late-time de Sitter state $P_{\text{dS}}(1, 2)$ ($q = -1$, $\Omega_{\text{DE}} = 1$) possesses a negative transverse eigenvalue $\mu_1 = -3$, confirming that it serves as a stable cosmological attractor.

Our kinematic and geometric diagnostic analysis further corroborates the viability of the reconstructed model. Both the deceleration parameter $q(z)$ and the effective equation of state $w_{\text{eff}}(z)$ exhibit a smooth transition from early deceleration to late-time acceleration without crossing the phantom boundary ($w_{\text{eff}} > -1$). Consistently, the $Om(z)$ diagnostic displays a negative slope across all tested values of $\gamma$, while the Statefinder trajectories evolve through the quintessence region ($r < 1, s > 0$) before asymptotically approaching the $\Lambda\text{CDM}$ fixed point $(1, 0)$.

By solving the modified sub-horizon matter perturbation equation, we demonstrated that the enhanced Hubble friction at intermediate redshifts ($z \sim 0.5\text{--}1.5$) suppresses the growth observable $f\sigma_8(z)$ at low redshifts. This provides a natural, expansion-driven resolution to the persistent cosmic $\sigma_8 / S_8$ tension between early-universe CMB observations and low-redshift RSD surveys.

These results establish reconstructed $f(R)$ Fractional Holographic Dark Energy as a viable geometric alternative to $\Lambda\text{CDM}$ for describing both the background expansion history and large-scale structure formation.

\section*{Declaration of competing interest}
The authors declare that they have no known competing financial interests or personal relationships that could have appeared to influence the work reported in this paper.

\section*{Data availability}
No data was used for the research described in the article.

\section*{Funding Statement}
There is no funding to report for this article.

\begin{acknowledgments}
CR and PR acknowledge the Inter-University Centre for Astronomy and Astrophysics (IUCAA), Pune, India, for providing academic facilities and hospitality through the Visiting Associateship Programme. SK expresses gratitude to IUCAA for support during an academic visit where this work was carried out.
\end{acknowledgments}


\end{document}